\documentclass[aps,pra,twocolumn,showpacs,superscriptaddress]{revtex4-2}
\usepackage[colorlinks ,linkcolor=blue,anchorcolor=blue,citecolor=blue,urlcolor=blue]{hyperref}
\usepackage{graphicx}
\usepackage{epstopdf}
\usepackage{soul, color, xcolor}
\usepackage{bm}
\usepackage{amsmath,amssymb,amsfonts}
\usepackage{appendix}

\def\be{\begin{equation}} \def\ee{\end{equation}}
\def\bea{\begin{eqnarray}} \def\eea{\end{eqnarray}}

\begin{document}
\title{Nonlinear Electrical Spin Generation in Centrosymmetric Noncollinear Magnets}
\author{Zhichao Zhou}
\affiliation{Center for Quantum Transport and Thermal Energy Science, Institute of Physics Frontiers and Interdisciplinary Sciences, School of Physics and Technology, Nanjing Normal University, Nanjing 210023, China}
\author{Shuxian Sun}
\affiliation{Center for Quantum Transport and Thermal Energy Science, Institute of Physics Frontiers and Interdisciplinary Sciences, School of Physics and Technology, Nanjing Normal University, Nanjing 210023, China}
\author{Xinyi Wang}
\affiliation{Center for Quantum Transport and Thermal Energy Science, Institute of Physics Frontiers and Interdisciplinary Sciences, School of Physics and Technology, Nanjing Normal University, Nanjing 210023, China}
\author{Jie Zhang}
\affiliation{Center for Quantum Transport and Thermal Energy Science, Institute of Physics Frontiers and Interdisciplinary Sciences, School of Physics and Technology, Nanjing Normal University, Nanjing 210023, China}
\author{Xiao Li}
\email{lixiao@njnu.edu.cn}
\affiliation{Center for Quantum Transport and Thermal Energy Science, Institute of Physics Frontiers and Interdisciplinary Sciences, School of Physics and Technology, Nanjing Normal University, Nanjing 210023, China}
\begin{abstract}
As a class of unconventional magnets, noncollinear magnets host multiple magnetic sublattices with distinct moment orientations, and offer enormous applications in spintronics. 
However, in centrosymmetric noncollinear magnets, the lack of conventional spin generation induced by electric field limits efficient all-electrical control of magnetic order. 
Here, we investigate nonlinear spin generation in centrosymmetric noncollinear magnets by symmetry analyses, tight-binding and first-principles calculations. 
Nonlinear spin generations are found to emerge in the nonrelativistic regime, with distinct symmetry-allowed components for time-reversal-odd and time-reversal-even contributions in coplanar magnetization. 
Both total and site-resolved responses can be tuned by the electric-field orientation, enabling different patterns of spin torques on selected pairs of sublattices or all sublattices, while the magnetization rotation gives rise to constant torques. 
Spin canting and spin-orbit coupling further activate additional spin-generation components.  
Moreover, nonvanishing nonlinear spin generations are predicted in a typical Kagome magnet, Fe$_3$C$_6$O$_6$. 
Our findings identify the symmetry selection and nonrelativistic route for nonlinear spin generation, and suggest opportunities for electrical control of noncollinear magnetic order. 
\end{abstract}
\maketitle

\textit{\color{blue}Introduction.---}
As a central focus of spintronics, electrical control of spin is highly desirable and enables low-power manipulation of magnetization without external magnetic field. 
Nonequilibrium spin induced by electric field provides an effective route towards this goal. 
The electrical spin generations have been widely used in ferromagnets and collinear antiferromagnets for magnetization reorientation, domain-wall motion, etc., via spin torques \cite{Baltz2018, Manchon2019, Song2021, Fert2024}. 
Meanwhile, noncollinear magnetization, with multiple magnetic sublattices having distinct moment orientations, has recently emerged as a rapidly growing topic \cite{Yin2022b, Rimmler2025}, and exhibits exotic properties such as momentum-space spin and valley splittings \cite{Yuan2020, Zhu2024, Zhou2024}, anomalous and topological Hall effect \cite{Nagaosa2001,Chen2014, Zhou2016, Zhou2019, Zhou2023}, and spin ice state \cite{ZhaoK2020, ZhaoK2024}. 
All-electrical control of magnetic order has also been realized in noncollinear antiferromagnets such as Mn$_3$Sn \cite{Tsai2020, Deng2023}. 
In a broad class of noncollinear magnets across a wide range of spin space groups, there are a large number of magnets possessing the spatial inversion symmetry $\mathcal{P}$ \cite{Song2026}.  
For example, a simple Kagome monolayer is centrosymmetric both globally and at each magnetic site \cite{Chen2014, LinN2021, Denawi2023}. 
However, the inversion symmetry forbids linear electrical spin generation, $\delta\bm{s}\propto\bm{E}$. 
This is because the nonequilibrium spin $\delta\bm{s}$ is $\mathcal{P}$-even, whereas the electric field $\bm{E}$ is $\mathcal{P}$-odd. 
The opposite parities force the linear response to vanish, thereby precluding electrical control of magnetic order through this mechanism in centrosymmetric noncollinear magnets \cite{Manchon2019}.

Nonlinear spin generation (NSG) may offer opportunities for electrical control of spin in centrosymmetric noncollinear magnets, where $\delta\bm{s}$ is generated as a second-order response to the electric field, i.e. $\delta\bm{s}\propto\bm{E}^2$. 
Since $\bm{E}^2$ is $\mathcal{P}$-even like $\delta\bm{s}$, NSG is thus allowed in centrosymmetric systems. 
This effect has been studied in centrosymmetric ferromagnets\cite{Xiao2022, Xiao2023}, antiferromagnets\cite{Cao2026}, and altermagnets\cite{Zhang2026, Pan2026}, but its realization in noncollinear magnets remains to be explored. 
It is particularly intriguing to create the NSG in noncollinear magnets. 
First, there are multiple magnetic sublattices in noncollinear magnets, which may support richer site-resolved NSG and associated magnetic dynamics. 
Second, given that noncollinear magnetic order may take over the role of the spin-orbit coupling (SOC) \cite{Nagaosa2000, Nagaosa2001, Taguchi2001, Zhou2019, Zhou2023, Zhou2024}, the NSG is likely to arise in the nonrelativistic regime, and thus be accessible in light-element materials. 

In this paper, by symmetry analyses, tight-binding model and first-principles calculations, we investigate the NSG in centrosymmetric noncollinear magnets, considering both the total and site-resolved responses in the absence and presence of the SOC.
Generic symmetry analyses and tight-binding calculations of a coplanar Kagome magnet demonstrate that, in the nonrelativistic limit, time-reversal-odd ($\mathcal{T}$-odd) and time-reversal-even ($\mathcal{T}$-even) NSGs are confined in the spin plane and directed along its normal, respectively, which is protected by the spin-only symmetry.  
Owing to the decouple of the spin and crystal spaces, the site-resolved NSG are invariant with in-plane magnetization rotations in respective local coordinates, thereby producing stable spin torques to drive the magnetic dynamics. 
In contrast, the electric-field rotation is found to enable modulations of relative magnitudes and signs of the site-revolved NSGs.
Varied spin torques can be thus created on any pair of sublattices or all sublattices, depending on electric-field direction.
In addition, more nonzero response channels of NSGs are opened by introducing the spin canting, and the SOC makes site-resolved NSGs depend on the in-plane magnetization orientation. 
The first-principles calculations predict NSGs in realistic materials, with the Fe$_3$C$_6$O$_6$ monolayer serving as a representative example. 
Our studies extend NSG to noncollinear magnets and the nonrelativistic regime, paving the way for energy-efficient electrical control of noncollinear magnetic order.

\textit{\color{blue}Symmetry analyses.---}
Before considering a specific mechanism and model, we first elucidate the symmetry constraints of NSGs in a coplanar magnet, using spin group symmetries within a nonrelativistic framework \cite{Liu2022, Xiao2024SSG, Chen2024SSG, Jiang2024SSG, Zhu2025, GonzalezHernandez2024, Chakraborty2025, Hu2025Chiral}. 
Under the action of an electric field, second-order NSG is expressed as $\delta s_{a}=\chi_{abc}E_bE_c.$
Here, $a, b, c$ denote the Cartesian coordinates. 
$\delta s_{a}$ is the NSG along the $a$ direction, and $E_{b,c}$ represent electric-field components. 
$\chi$ is the corresponding response tensor. 
The Einstein summation is adopted in the expression. 
According to the transformation under time-reversal $\mathcal{T}$, $\chi$ is divided into two parts, i.e. $\mathcal{T}$-odd $\chi^{\text{o}}$ and $\mathcal{T}$-even $\chi^{\text{e}}$.  
To distinguish different magnetic sublattices in a coplanar magnet, an extra subscript $i$ can be further introduced into $\delta s$ and $\chi$. 
Taking into account the spin group symmetry, the tensor element $\chi^{\text{o/e}}_{abc,i}$ satisfies the transformation rule, 
\begin{equation}
\chi^{\text{o/e}}_{a'b'c',i'}=\eta U_{a'a}R_{b'b}R_{c'c}\chi^{\text{o/e}}_{abc,i}.\label{eq_tensor}
\end{equation}
Here, $U$ and $R$ are the orthogonal transformation matrices for symmetry operations on spin and crystal spaces, respectively. 
The sublattices $i$ and $i'$ are related by the crystal symmetry operation.
For $\chi^{\text{o}}_{abc,i}$, $\eta$ is always $+1$. 
As for $\chi^{\text{e}}_{abc,i}$, $\eta=\pm1$ under the spin group operation without and with $\mathcal{T}$, respectively. 

In a coplanar magnetic configuration, there is a spin-only symmetry, $C_{2z}\mathcal{T}$, which denotes a two-fold rotation $C_{2z}$ in spin space around the axis perpendicular to the spin plane followed by the $\mathcal{T}$ operation. 
Introducing the symmetry into the Eq. \ref{eq_tensor} with the crystal space unchanged, it is found that $\chi^{\text{o}}_{zbc,i}=0$ and $\chi^{\text{e}}_{xbc,i}=\chi^{\text{e}}_{ybc,i}=0$ for in-plane electric field. 
That is, $\mathcal{T}$-odd NSG is confined to the spin plane, whereas the $\mathcal{T}$-even one is perpendicular to it, which hold for both the site-resolved NSG and total NSG. 
There are thus two noteworthy points. 
First, the NSG is nonvanishing in the nonrelativistic limit, implying that it can arise in light-element materials with weak spin-orbit coupling. 
Second, this symmetry selection for the $\mathcal{T}$-odd and $\mathcal{T}$-even NSG is generic and independent of the specific model and microscopic mechanism.  
As for a specific model, additional spin group symmetries may introduce more constraints on $\chi$ by Eq. \ref{eq_tensor}, which will be discussed later.

\begin{figure}[tb]
\centering
\includegraphics[width=\columnwidth]{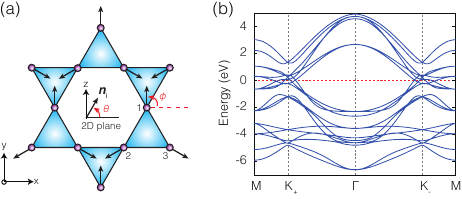}
\caption{The model of a Kagome magnet. 
(a) The Kagome lattice with noncollinear magnetism. 
The arrows on three sublattices denote directions of magnetic moments, which are described by the azimuthal angle $\phi$ and canting angle $\theta$. 
(b) Nonrelativistic band structure for the coplanar magnetic configuration. 
The Fermi level is set at the $2/3$ filling and taken as the zero energy.}\label{fig1}
\end{figure}

\textit{\color{blue}Tight-binding model of a Kagome magnet.---}
Taking one step further from the generic symmetry analyses, we then investigate the NSGs in a two-dimensional Kagome lattice with coplanar antiferromagnetization. 
Figure \ref{fig1} (a) shows a pristine Kagome lattice. 
There are three inequaivalent sublattices labelled 1-3, which form upward- and downward-triangles with equal bond lengths.  
A coplanar antiferromagnetization is introduced on the lattice, with the three sublattices possessing equal magnetic moments and their magnetization directions separated by an angular spacing of $2\pi/3$. 
For this coplanar antiferromagnetic configuration, its spin group is generated by the symmetries $[E||\mathcal{P}]$, $[C_{3z}||C_{6z}^{-1}]$, $[C_{2,\bm{n}_{1}}||C_{2x}]$, and $[C_{2z}\mathcal{T}||E]$ (i.e. the aforementioned $C_{2z}\mathcal{T}$). 
Here, $E$ denotes the identity. 
$C_{2,\bm{n}_{1}}$ is a two-fold spin rotation around the axis $\bm{n}_{1}$ that is along the magnetic moment of the sublattice $1$. 
It is noted that the spatial inversion $\mathcal{P}$ is present in the Kagome lattice and relates the same sublattice, which excludes the linear spin generation on each sublattice \cite{Manchon2019} and allows the NSG to be clearly manifested.

With $p_x$, $p_y$, and $p_z$ orbitals considered, a multi-orbital tight-binding model is constructed as, 
\begin{equation}
 H=\sum_{\langle ij\rangle,\alpha\beta,s}
t_{ij}^{\alpha\beta}c^\dagger_{i\alpha s}c_{j\beta s}
-J\sum_{i,\alpha,ss'}c^\dagger_{i\alpha s}
(\bm{n}_i\cdot \bm\sigma)_{ss'}c_{i\alpha s'} .\label{eq_H}
\end{equation}
Here, the model includes two terms, i.e. the nearest-neighbor hoppings and exchange interactions between itinerant electrons and local magnetic moments, with $t_{ij}^{\alpha\beta}$ and $J$ being corresponding strength parameters. 
 $c^\dagger_{i\alpha s} (c_{i\alpha s})$ is the creation (annihilation) operator for an electron on orbital $\alpha$ $(\alpha=p_x, p_y, p_z)$ with spin $s$ $(s=\uparrow,\downarrow)$ at site $i$. 
 $\bm\sigma$ is the vector of spin Pauli matrice. 
As mentioned above, $\bm{n}_i$ is the unit vector of the local magnetic moment of the sublattice $i$. 
$\bm{n}_1$ is described as $(\cos \phi, \sin \phi)$ for in-plane magnetization, with $\phi$ is the azimuthal angle with respect to $x$-axis. 
 Considering $\bm{n}_2$ and $\bm{n}_3$ can be obtained via the rotation of $\bm{n}_1$ by $2\pi/3$ and $4\pi/3$, $\phi$ is the only index to determine the orientation of the coplanar antiferromagnetization.
The momentum-space Hamiltonian after the Fourier transformation and associated parameters are provided in the Supplementary Materials (SM) \cite{SM_NSG}.

Figure \ref{fig1} (b) demonstrates the tight-binding band structure of the Kagome magnet, with the Fermi energy set at $2/3$ filling. 
It is seen that the band structure exhibit a metallic feature. 
Dispersive bands and relatively flat bands coexist, which is a typical characteristic of the Kagome lattice \cite{Yin2022b}. 
Besides, the bands does not change with the in-plane rotation of the magnetization indexed by $\phi$. 
It is because different orientations are related by only a spin rotation around the $z$-axis, which has no effects on the energies of two terms in Eq. \ref{eq_H} when the SOC is absent.

\begin{figure}[t]
\centering
\includegraphics[width=\columnwidth]{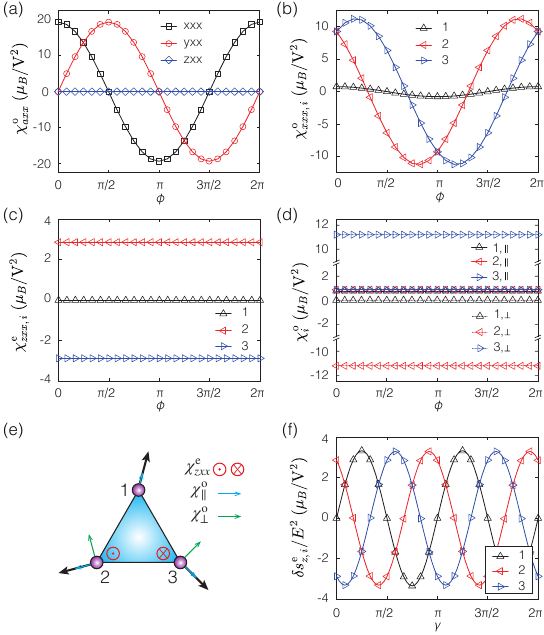}
\caption{Nonrelativistic NSGs for coplanar magnetization at the chemical potential of $0.15$ eV. 
(a) Total $\mathcal{T}$-odd NSGs. 
(b) Site-resolved $\mathcal{T}$-odd NSGs along the $x$-axis. 
(c) Site-resolved out-of-plane $\mathcal{T}$-even NSGs. 
(d) Site-resolved $\mathcal{T}$-odd NSGs in local coordinates. 
In (a)-(d), the NSGs are given as functions of $\phi$ with the electric field along the $x$-axis. 
(e) The schematic of site-resolved NSGs in local coordinates. 
(f) Site-resolved out-of-plane $\mathcal{T}$-even NSGs as functions of the electric-field direction.
}\label{fig2}
\end{figure}

We further calculate the NSGs in the Kagome magnets with coplanar antiferromagnetization, where $\mathcal{T}$-odd and $\mathcal{T}$-even contributions are considered to originate from the Berry connection polarizability \cite{Xiao2022} and the anomalous spin polarizability dipole \cite{Xiao2023}, respectively. 
The former accounts for the spin expectation corrected to second order in electric field, and the latter arises when the electric field acts on both the spin expectation and the Fermi distribution at first order, resulting in second-order spin responses. 
Both two NSG contributions are related to intrinsic band geometry, and their expressions are given in SM \cite{SM_NSG}.  
Figure \ref{fig2} (a) shows evolutions of tensor elements of the total NSG, $\chi^{\text{o}}_{axx}$ ($a=x,y,z$), with the angle $\phi$ at a representative chemical potential $\mu=0.15$ eV, while the variation of the tensor element with $\mu$ are presented in SM \cite{SM_NSG}. 
Here, $\chi^{\text{o}}_{axx}$ corresponds to $\mathcal{T}$-odd NSG $\delta s_a$ under the electric field along a representative in-plane direction, namely the $x$-axis. 
It is found that both $\chi^{\text{o}}_{xxx}$ and $\chi^{\text{o}}_{yxx}$ exhibit a period of $2\pi$, and follow cosine and sine functions, respectively, while $\chi^{\text{o}}_{zxx}$ vanishes. 
That is, the $\mathcal{T}$-odd contribution creates only in-plane NSGs for the coplanar magnet, which agrees with the above symmetry analyses. 
The nonvanishing total in-plane NSGs from the $\mathcal{T}$-odd contribution can transfer the angular momentum to adjacent magnetic layer via proximity exchange effect, thereby exerting a spin torque on the magnetic moment of the adjacent layer. 
In contrast, the $\mathcal{T}$-even $\chi^{\text{e}}_{axx}$ is found to vanish, which is ensured by the additional symmetry $[C_{2,\bm{n}_{1}}||C_{2x}]$ of the Kagome magnet together with $[C_{2z}\mathcal{T}||E]$.

Besides the proximity effect, the NSG can also produce a spin torque locally acting on the magnetic moments of the Kagome magnet. 
We thus further calculate the site-resolved NSGs and associated spin torques. 
Figure \ref{fig2} (b) and (c) display the site-resolved $\chi^{\text{o}}_{xxx,i}$ and $\chi^{\text{e}}_{zxx,i}$ as functions of $\phi$, respectively, while $\chi^{\text{o}}_{yxx,i}$ is similar to $\chi^{\text{o}}_{xxx,i}$ and not shown. 
For $\chi^{\text{o}}_{xxx,i}$, three sublattices all exhibit trigonometric dependences on $\phi$. 
The amplitudes of NSGs on sublattices 2 and 3 are identical, but different from that of the sublattice 1. 
More interestingly, some site-resolved $\mathcal{T}$-even $\chi^{\text{e}}_{zxx,i}$ are nonzero, distinct from the vanishing total NSG. 
To be specific, the out-of-plane $\mathcal{T}$-even NSGs from sublattices 2 and 3 have equal magnitude but opposite directions. 
The nonvanishing out-of-plane component of the $\mathcal{T}$-even NSGs is also consistent with the generic symmetry analyses. 

After considering site-resolved NSGs, associated site-resolved torques, $\boldsymbol\tau_i$, are then studied.  
For the out-of-plane $\mathcal{T}$-even NSG, it is perpendicular to in-plane local magnetic moments and associated spin torque is in-plane by the relation $\boldsymbol\tau_i \propto \bm{n}_i\times\delta \bm{s}_i$.  According to Figure \ref{fig2} (c), the torques on sublattices 2 and 3 have the same magnitudes but form an angle of $\pi/3$, while the torque on the sublattice 1 is zero.  
Turning to the in-plane $\mathcal{T}$-odd NSG, the torque arises solely from the component perpendicular to the local magnetic moment. 
The $\mathcal{T}$-odd NSG in Figure \ref{fig2} (b) is thus decomposed into the parallel component $\chi^{\text{o}}_{\parallel,i}$ and the in-plane perpendicular component $\chi^{\text{o}}_{\perp,i}$ in respective local coordinate of magnetic moment, as shown in Figure \ref{fig2} (d). 
It is found that neither $\chi^{\text{o}}_{\parallel,i}$ nor $\chi^{\text{o}}_{\perp,i}$ varies with the angle $\phi$ of the magnetization orientation, similar to the out-of-plane $\mathcal{T}$-even NSG, which is also due to the decoupling of spin and crystal spaces. 
Moreover, for the in-plane perpendicular component, $\chi^{\text{o}}_{\perp, 1}=0$ and $\chi^{\text{o}}_{\perp, 2}=-\chi^{\text{o}}_{\perp, 3}$. 
The in-plane perpendicular components of NSG can induce opposite out-of-plane spin torques on sublattices 2 and 3. 
As for the parallel component, $\chi_{\parallel,1}^{\text{o}}\ne 0$ and $\chi_{\parallel,2}^{\text{o}}= \chi_{\parallel,3}^{\text{o}}$. 

The site-resolved $\mathcal{T}$-odd and $\mathcal{T}$-even NSGs are summarized in Figure \ref{fig2} (e). 
For the sublattice 1, the NSG has only the in-plane parallel component. 
As for the sublattices 2 and 3, out-of-plane components are opposite, and in-plane perpendicular components are also regarded as opposite in local coordinates, while in-plane parallel components are equal in magnitude.  
Together with Figure \ref{fig2} (c) and (d), it is also noted that the above site-resolved NSGs are independent of the magnetization orientation, which produce stable spin torques to drive the magnetic dynamics of the Kagome magnet.

\textit{\color{blue}Electric-field tunable NSG.---} 
While the magnetization rotation is studied above, the electric field is likely to be another experimental accessible knob for manipulating the NSG, which is investigated in the following. 

Figure \ref{fig2} (f) presents site-resolved $\mathcal{T}$-even NSGs as functions of the in-plane electric-field orientation, with $\gamma$ being the azimuthal angle of the electric field. 
In sharp contrast to the case of the magnetization rotation in Figure \ref{fig2} (c), these out-of-plane NSGs vary with the rotation of the electric field, and display trigonometric dependences on $\gamma$ with the $\pi$ periodicity. 
Specifically, the NSGs of three sublattices behave like $\sin(2\gamma)$, $\sin(2\gamma+2\pi/3)$, $\sin(2\gamma-2\pi/3)$, respectively, which can be derived using the Eq. \ref{eq_tensor} with the symmetries $[C_{3z}||C_{6z}^{-1}]$ and $[C_{2,\bm{n}_{1}}||C_{2x}]$ (see SM \cite{SM_NSG}). 
According to above relations, for $\gamma=l\pi/6$ with $l$ being an integer, the NSG from one sublattice is zero, and those from the other two sublattices are opposite. 
By selecting the electric-field direction, the NSGs and associated spin torques can thus be created from any pair of sublattices. 
As for generic angles, the NSG from all sublattices are nonzero, and their signs and relative magnitudes are changed with $\gamma$. 
In addition, the total $\mathcal{T}$-even NSG from all sublattices are still vanishing. 
Besides, the site-resolved $\mathcal{T}$-odd NSG can also be modulated by the electric-field orientation, which is provided in SM \cite{SM_NSG}. 
As a result, the relative magnitude of the $\mathcal{T}$-odd and $\mathcal{T}$-even contributions are tunable as well. 
The highly tunable site-resolved NSGs are expected to enable a variety of magnetic dynamics in the Kagome magnet.

\begin{figure}[t]
\centering
\includegraphics[width=\columnwidth]{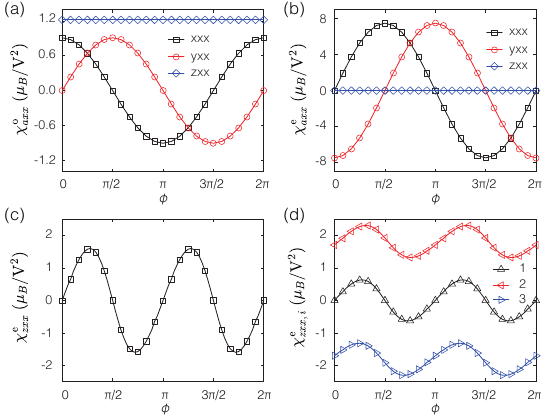}
\caption{Evolutions of NSGs with $\phi$ for the spin canting and inclusion of SOC. 
(a) Total $\mathcal{T}$-odd NSGs for the spin canting. 
(b) Total $\mathcal{T}$-even NSGs for the spin canting. 
(c) Total out-of-plane $\mathcal{T}$-even NSG with the SOC. 
(d) Site-resolved counterparts of (c). 
In (a)-(d), the electric field is along the $x$-axis, and the chosen chemical potential is the same with the nonrelativistic case of the coplanar magnetization, i.e. $\mu=0.15$ eV. 
For the spin canting, $\theta=\pi/6$. 
}\label{fig3}
\end{figure}

\textit{\color{blue}Effects of spin canting and spin-orbit coupling.---} 
As shown above, there are symmetry selections of the NSG components for the coplanar magnetization. 
The departure of the coplanar magnetic configuration may create more nonzero NSG components by breaking the spin-only symmetry $C_{2z}\mathcal{T}$. 
The noncoplanar magnetization can be introduced by spin canting via external magnetic field or spin torque \cite{Rout2019, Gao2019, LiXK2023}. 
We then investigate the influences of spin canting on NSGs in the Kagome magnet, with all three local magnetic moments tilted out of the plane by the same canting angle $\theta$. 
Figures \ref{fig3} (a) and (b) present the total $\mathcal{T}$-odd and $\mathcal{T}$-even NSGs as functions of the magnetization angle $\phi$, with the canting angle $\theta=\pi/6$. 
By comparing with the above coplanar case, the spin canting gives rise to more nonzero components, i.e. out-of-plane component for the $\mathcal{T}$-odd NSG and in-plane components for the $\mathcal{T}$-even NSG. 
Besides, the site-resolved NSG are also provided in SM \cite{SM_NSG}, and they are still invariant with $\phi$ in the local coordinate when the SOC is absent. 

On the other hand, when going from the nonrelativistic limit to the relativistic case, the spin group symmetry gives way to the magnetic group symmetry. 
Accordingly, the NSGs in the Kagome magnet may undergo changes as well. 
With the coplanar magnetization kept, the atomic SOC is introduced into the Hamiltonian in Eq. \ref{eq_H} as \cite{Liu2011b}, 
 \begin{equation}
 H_{\rm SOC}=\lambda\sum_{i,\mu\nu,ss'}c^\dagger_{i\mu s}
(\bm\ell_{\mu\nu}\cdot\bm\sigma_{ss'})c_{i\nu s'} .\label{eq:atomicSOC}
\end{equation}
Here, $\lambda$ is the SOC strength, and $\bm\ell$ is the matrix representation of the orbital angular momentum in the $p$-orbital basis.
Figures \ref{fig3} (c) and (d) present total and site-resolved $\mathcal{T}$-even NSGs as functions of $\phi$. 
It is found that the $\mathcal{T}$-even NSGs have only the out-of-plane component, which is similar to the nonrelativistic case. 
It is because when the SOC is included, the magnetic group symmetry $\mathcal{M}_z \mathcal{T}$ ($\mathcal{M}_z$ is the horizontal mirror) takes over the role of the spin-only symmetry $C_{2z} \mathcal{T}$ and yields the same symmetry selection. 
Different from the nonrelativistic case, the total out-of-plane $\mathcal{T}$-even NSG becomes nonzero and varies with $\phi$ in Figure \ref{fig3} (c), owing to the breaking of the spin group symmetry $[C_{2,\bm{n}_{1}}||C_{2x}]$ via the SOC. 
Similarly, the site-resolved NSGs change with $\phi$ in Figure \ref{fig3} (d).

\begin{figure}[t]
\centering
\includegraphics[width=\columnwidth]{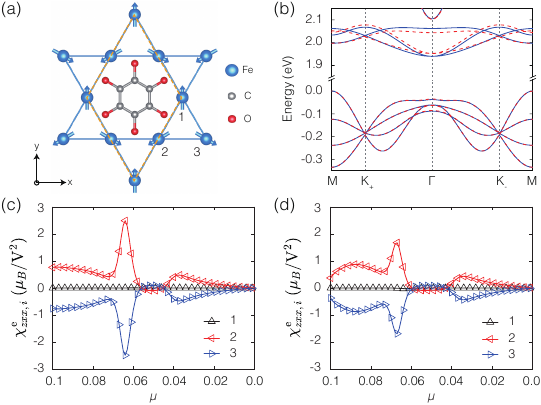}
\caption{First-principles calculations of the Fe$_3$C$_6$O$_6$ monolayer with coplanar $120^\circ$ antiferromagnetization. 
(a) The top view of the monolayer with arrows denoting local moments of Fe atoms. 
The unit cell of the monolayer is bounded by dashed lines. 
(b) The band structures without and with the SOC represented by blue solid lines and red dashed lines, respectively, where the valence band maximum is set to zero energy. 
(c) and (d) The out-of-plane site-resolved $\mathcal{T}$-even NSGs as functions of the chemical potential $\mu$, without and with considering the SOC, respectively. 
In (a)-(d), the azimuthal angle of the magnetization $\phi$ is chosen as $\pi/2$.}
\label{fig4}
\end{figure}

\textit{\color{blue}First-principles calculations of Fe$_3$C$_6$O$_6$ monolayer.---}
Taking the Fe$_3$C$_6$O$_6$ monolayer as a concrete example, we demonstrate the above theory in realistic materials. 
The metal-organic framework Fe$_3$C$_6$O$_6$ have recently been synthesized in experiments \cite{LinN2021}. 
Figure \ref{fig4} (a) shows the crystal structure of the Fe$_3$C$_6$O$_6$ monolayer. 
In the monolayer, there are three Fe sublattices which form a Kagome lattice of corner-sharing triangles, linked by planar C$_6$O$_6$ organic ligand. 
The magnetic ground state of the monolayer hosts a coplanar 120$^\circ$ noncollinear spin textures on the three Fe sublattices. 
As a result, the monolayer has the same symmetry with the Kagome model in Figure \ref{fig1} (a). 
By first-principles calculations, the in-plane lattice constant of the monolayer is $7.82$ \AA\space and the local magnetic moment of each Fe atom is $3.7$ $\mu_B$. 
Figure \ref{fig4} (b) presents the band structure of the Fe$_3$C$_6$O$_6$ monolayer without and with the SOC. 
The band structure without and with the SOC are very similar besides small energy shifts, especially for the valence band, suggesting the SOC has a minor effect on the band structures of the monolayer.  
The monolayer is found to exhibit the characteristic of an indirect-band-gap semiconductor, with the conduction band minimum and valence band maximum being located at $\Gamma$ and $M$ points, respectively. 
The indirect band gap is calculated to be $1.94$ eV for the nonrelativistic case and $1.95$ eV for the relativistic case.  

Site-resolved $\mathcal{T}$-even NSGs in the Fe$_3$C$_6$O$_6$ monolayer are then calculated by the Wannier-based tight-binding Hamiltonians \cite{Mostofi2008, Mostofi2014, Pizzi2020}, where the out-of-plane NSG is found to be the only component, agreeing with the model calculations. 
Figure \ref{fig4} (c) and (d) presents the out-of-plane site-resolved $\mathcal{T}$-even NSGs without and with the SOC, within the energy range of the valence band edge. 
It is seen that the NSGs vary with the chemical potential $\mu$, and the trends are similar for the cases without and with the SOC. 
The NSG of the sublattice 2 and 3 always have equal magnitude but opposite signs, while that of the sublattice 1 is still zero, which also supports the findings based on the model calculations.

\textit{\color{blue}Discussion and summary.---}
Both $\mathcal{T}$-odd and $\mathcal{T}$-even NSG are taken into account above. 
They can be distinguished by the scaling law of the relaxation time $\tau$, with the former is independent of $\tau$, whereas the latter scales linearly with $\tau$. 
These contributions may also play different roles in magnetic dynamics. 
According to their variation with the magnetization orientation, associated spin torques may contain field-like and damping-like contributions, which can be studied using Landau-Lifshitz-Gilbert equations \cite{Gambardella2011, Manchon2019}. 
In magnetic dynamics, the roles of electric-field direction and the SOC strength also merit discussion. 

Beyond spin generation, nonlinear orbital polarization induced by electric field is expected to provide another possible contribution to nonequilibrium magnetic responses \cite{Pan2026}. 
The nonlinear orbital polarization is also worth investigating. 
In the nonrelativistic regime, spin and orbital angular momenta transform differently under symmetry operations. 
That is, spin follows the spin-space transformation, whereas orbital angular momentum follows the crystal-space transformation, with the time reversal reversing both. 
Consequently, nonlinear orbital polarization does not directly inherit the symmetry selections of NSG, and probably leads to orbital torques with different orientations acting on the magnetic order.

In summary, NSGs in centrosymmetric noncollinear magnets are investigated in the nonrelativistic and relativistic regimes. 
The symmetry selections for NSGs are established. 
The site-resolved NSGs are highly tunable by the electric field, which produces rich patterns of spin torques on magnetic sublattices. 
Nonvanishing NSGs are further demonstrated in a real material, Fe$_3$C$_6$O$_6$. 
Our studies provide opportunities for low-power all-electrical control of noncollinear magnetic order. 

{\color{blue}\textit{Acknowledgments}} -- 
We are supported by the National Natural Science Foundation of China (Nos. 12374044, 12004186, 11904173). 

\bibliographystyle{apsrev4-2}
\bibliography{QAH}

@article{Baltz2018,
  author  = {V. Baltz and A. Manchon and M. Tsoi and T. Moriyama
             and T. Ono and Y. Tserkovnyak},
  title   = {Antiferromagnetic spintronics},
  journal = {Rev. Mod. Phys.},
  volume  = {90},
  pages   = {015005},
  year    = {2018},
  doi     = {10.1103/RevModPhys.90.015005}
}

@article{Cao2026,
  author  = {Cao, Jin and Wu, Weikang and Liu, Huiying and Lai, Shen
             and Xiao, Cong and Xie, X. C. and Yang, Shengyuan A.},
  title   = {Electrical manipulation of centrosymmetric antiferromagnets
             by {N{\'e}el} torque},
  journal = {Rep. Prog. Phys.},
  volume  = {89},
  pages   = {098005},
  year    = {2026},
  doi     = {10.1088/1361-6633/aea365}
}

@article{Chakraborty2025,
  author = {Chakraborty, A. and Hellenes, A. B. and Jaeschke-Ubiergo, R. and Jungwirth, T. and {\v S}mejkal, L. and Sinova, J.},
  title = {Highly efficient non-relativistic {Edelstein} effect in nodal {$p$}-wave magnets},
  journal = {Nat. Commun.},
  volume = {16},
  pages = {7270},
  year = {2025},
  doi = {10.1038/s41467-025-62516-0}
}

@article{Chen2014,
  title = {Anomalous Hall Effect Arising from Noncollinear Antiferromagnetism},
  author = {Chen, Hua and Niu, Qian and MacDonald, A. H.},
  journal = {Phys. Rev. Lett.},
  volume = {112},
  issue = {1},
  pages = {017205},
  numpages = {5},
  year = {2014},
  month = {Jan},
  publisher = {American Physical Society},
  doi = {10.1103/PhysRevLett.112.017205},
  url = {https://link.aps.org/doi/10.1103/PhysRevLett.112.017205}
}

@article{Chen2024SSG,
  author  = {Chen, Xiaobing and Ren, Jun and Zhu, Yanzhou
             and Yu, Yutong and Zhang, Ao and Liu, Pengfei
             and Li, Jiayu and Liu, Yuntian and Li, Caiheng
             and Liu, Qihang},
  title   = {Enumeration and Representation Theory of Spin Space Groups},
  journal = {Phys. Rev. X},
  volume  = {14},
  pages   = {031038},
  year    = {2024},
  doi     = {10.1103/PhysRevX.14.031038}
}

@article{Denawi2023,
  title = {Metal-organic kagome systems as candidates to study spin liquids, spin ice or the quantum anomalous Hall effect},
  author = {Denawi, Adam Hassan and Bouju, Xavier and Abel, Mathieu and Richter, Johannes and Hayn, Roland},
  journal = {Phys. Rev. Mater.},
  volume = {7},
  issue = {7},
  pages = {074201},
  numpages = {14},
  year = {2023},
  month = {Jul},
  publisher = {American Physical Society},
  doi = {10.1103/PhysRevMaterials.7.074201},
  url = {https://link.aps.org/doi/10.1103/PhysRevMaterials.7.074201}
}

@article{Deng2023,
  author = {Y. Deng and X. Liu and Y. Chen and Z. Du and N. Jiang and C. Shen and E. Zhang and H. Zheng and H.-Z. Lu and K. Wang},
  title = {All-electrical switching of a topological non-collinear antiferromagnet at room temperature},
  journal = {Natl. Sci. Rev.},
  volume = {10},
  pages = {nwac154},
  year = {2023},
  doi = {10.1093/nsr/nwac154}
}

@article{Fert2024,
  author  = {A. Fert and R. Ramesh and V. Garcia and F. G. Sanchez
             and M. Bibes},
  title   = {Electrical control of magnetism by electric field
             and current-induced torques},
  journal = {Rev. Mod. Phys.},
  volume  = {96},
  pages   = {015005},
  year    = {2024},
  doi     = {10.1103/RevModPhys.96.015005}
}

@article{Gambardella2011,
  author  = {Gambardella, Pietro and Miron, Ioan Mihai},
  title   = {Current-induced spin--orbit torques},
  journal = {Philos. Trans. R. Soc. A},
  volume  = {369},
  number  = {1948},
  pages   = {3175--3197},
  year    = {2011},
  doi     = {10.1098/rsta.2010.0336},
  url     = {https://doi.org/10.1098/rsta.2010.0336}
}

@article{Gao2019,
  title = {Ordering phenomena of spin trimers accompanied by a large geometrical Hall effect},
  author = {Gao, Shang and Hirschberger, Max and Zaharko, Oksana and Nakajima, Taro and Kurumaji, Takashi and Kikkawa, Akiko and Shiogai, Junichi and Tsukazaki, Atsushi and Kimura, Shojiro and Awaji, Satoshi and Taguchi, Yasujiro and Arima, Taka-hisa and Tokura, Yoshinori},
  journal = {Phys. Rev. B},
  volume = {100},
  issue = {24},
  pages = {241115},
  numpages = {6},
  year = {2019},
  month = {Dec},
  publisher = {American Physical Society},
  doi = {10.1103/PhysRevB.100.241115},
  url = {https://link.aps.org/doi/10.1103/PhysRevB.100.241115}
}

@article{GonzalezHernandez2024,
  author = {Gonz{\'a}lez-Hern{\'a}ndez, R. and Ritzinger, P. and V{\'y}born{\'y}, K. and {\v Z}elezn{\'y}, J. and Manchon, A.},
  title = {Non-relativistic torque and {Edelstein} effect in non-collinear magnets},
  journal = {Nat. Commun.},
  volume = {15},
  pages = {7663},
  year = {2024},
  doi = {10.1038/s41467-024-51565-6}
}

@article{Hu2025Chiral,
  author = {Hu, M. and Janson, O. and Felser, C. and McClarty, P. and van den Brink, J. and Vergniory, M. G.},
  title = {Spin {Hall} and {Edelstein} effects in chiral non-collinear altermagnets},
  journal = {Nat. Commun.},
  volume = {16},
  pages = {8529},
  year = {2025},
  doi = {10.1038/s41467-025-64271-8}
}

@article{Jiang2024SSG,
  author  = {Jiang, Yi and Song, Ziyin and Zhu, Tiannian
             and Fang, Zhong and Weng, Hongming and Liu, Zheng-Xin
             and Yang, Jian and Fang, Chen},
  title   = {Enumeration of Spin-Space Groups: Toward a Complete
             Description of Symmetries of Magnetic Orders},
  journal = {Phys. Rev. X},
  volume  = {14},
  pages   = {031039},
  year    = {2024},
  doi     = {10.1103/PhysRevX.14.031039}
}

@article{LinN2021,
author = {Hua, Muqing and Xia, Bowen and Wang, Miao and Li, En and Liu, Jing and Wu, Tianhao and Wang, Yifan and Li, Ruoning and Ding, Honghe and Hu, Jun and Wang, Yongfeng and Zhu, Junfa and Xu, Hu and Zhao, Wei and Lin, Nian},
title = {Highly Degenerate Ground States in a Frustrated Antiferromagnetic Kagome Lattice in a Two-Dimensional Metal–Organic Framework},
journal = {J. Phys. Chem. Lett.},
volume = {12},
number = {15},
pages = {3733-3739},
year = {2021},
doi = {10.1021/acs.jpclett.1c00598},
URL = {https://doi.org/10.1021/acs.jpclett.1c00598}
}

@article{Liu2011b,
  title = {Low-energy effective Hamiltonian involving spin-orbit coupling in silicene and two-dimensional germanium and tin},
  author = {Liu, Cheng-Cheng and Jiang, Hua and Yao, Yugui},
  journal = {Phys. Rev. B},
  volume = {84},
  issue = {19},
  pages = {195430},
  numpages = {11},
  year = {2011},
  month = {Nov},
  publisher = {American Physical Society},
  doi = {10.1103/PhysRevB.84.195430},
  url = {https://link.aps.org/doi/10.1103/PhysRevB.84.195430}
}

@article{Liu2022,
  title = {Spin-Group Symmetry in Magnetic Materials with Negligible Spin-Orbit Coupling},
  author = {Liu, Pengfei and Li, Jiayu and Han, Jingzhi and Wan, Xiangang and Liu, Qihang},
  journal = {Phys. Rev. X},
  volume = {12},
  issue = {2},
  pages = {021016},
  numpages = {19},
  year = {2022},
  month = {Apr},
  publisher = {American Physical Society},
  doi = {10.1103/PhysRevX.12.021016},
  url = {https://link.aps.org/doi/10.1103/PhysRevX.12.021016}
}

@article{LiXK2023,
	title = {Field-linear anomalous {Hall} effect and {Berry} curvature induced by spin chirality in the kagome antiferromagnet {Mn3Sn}},
	volume = {14},
	issn = {2041-1723},
	url = {https://doi.org/10.1038/s41467-023-37076-w},
	doi = {10.1038/s41467-023-37076-w},
	number = {1},
	journal = {Nat. Commun.},
	author = {Li, Xiaokang and Koo, Jahyun and Zhu, Zengwei and Behnia, Kamran and Yan, Binghai},
	month = mar,
	year = {2023},
	pages = {1642},
}

@article{Manchon2019,
  author = {A. Manchon and J. \v{Z}elezn\'y and I. M. Miron and T. Jungwirth and J. Sinova and A. Thiaville and K. Garello and P. Gambardella},
  title = {Current-induced spin-orbit torques in ferromagnetic and antiferromagnetic systems},
  journal = {Rev. Mod. Phys.},
  volume = {91},
  pages = {035004},
  year = {2019},
  doi = {10.1103/RevModPhys.91.035004}
}

@article{Mostofi2008,
title = "wannier90: A tool for obtaining maximally-localised Wannier functions",
journal = "Comput. Phys. Commun.",
volume = "178",
number = "9",
pages = "685 - 699",
year = "2008",
issn = "0010-4655",
doi = "https://doi.org/10.1016/j.cpc.2007.11.016",
url = "http://www.sciencedirect.com/science/article/pii/S0010465507004936",
author = "Arash A. Mostofi and Jonathan R. Yates and Young-Su Lee and Ivo Souza and David Vanderbilt and Nicola Marzari"
}

@article{Mostofi2014,
title = "An updated version of wannier90: A tool for obtaining maximally-localised Wannier functions",
journal = "Comput. Phys. Commun.",
volume = "185",
number = "8",
pages = "2309 - 2310",
year = "2014",
issn = "0010-4655",
doi = "https://doi.org/10.1016/j.cpc.2014.05.003",
url = "http://www.sciencedirect.com/science/article/pii/S001046551400157X",
author = "Arash A. Mostofi and Jonathan R. Yates and Giovanni Pizzi and Young-Su Lee and Ivo Souza and David Vanderbilt and Nicola Marzari"
}

@article{Nagaosa2000,
  title = {Spin anisotropy and quantum Hall effect in the kagom\'e lattice: Chiral spin state based on a ferromagnet},
  author = {Ohgushi, Kenya and Murakami, Shuichi and Nagaosa, Naoto},
  journal = {Phys. Rev. B},
  volume = {62},
  issue = {10},
  pages = {R6065--R6068},
  numpages = {0},
  year = {2000},
  month = {Sep},
  publisher = {American Physical Society},
  doi = {10.1103/PhysRevB.62.R6065},
  url = {https://link.aps.org/doi/10.1103/PhysRevB.62.R6065}
}

@article{Nagaosa2001,
  title = {Orbital Ferromagnetism and Anomalous Hall Effect in Antiferromagnets on the Distorted fcc Lattice},
  author = {Shindou, Ryuichi and Nagaosa, Naoto},
  journal = {Phys. Rev. Lett.},
  volume = {87},
  issue = {11},
  pages = {116801},
  numpages = {4},
  year = {2001},
  month = {Aug},
  publisher = {American Physical Society},
  doi = {10.1103/PhysRevLett.87.116801},
  url = {https://link.aps.org/doi/10.1103/PhysRevLett.87.116801}
}

@article{Pan2026,
  author  = {Pan, Mingxiang and Liu, Feng and Huang, Huaqing},
  title   = {Orbital Altermagnetism in Two Dimensions},
  journal = {Phys. Rev. Lett.},
  volume  = {137},
  pages   = {016702},
  year    = {2026},
  doi     = {10.1103/l8fc-dp36}
}

@article{Pizzi2020,
doi = {10.1088/1361-648X/ab51ff},
url = {https://dx.doi.org/10.1088/1361-648X/ab51ff},
year = {2020},
month = {jan},
publisher = {IOP Publishing},
volume = {32},
number = {16},
pages = {165902},
author = {Giovanni Pizzi and Valerio Vitale and Ryotaro Arita and Stefan Blügel and Frank Freimuth and Guillaume Géranton and Marco Gibertini and Dominik Gresch and Charles Johnson and Takashi Koretsune and Julen Ibañez-Azpiroz and Hyungjun Lee and Jae-Mo Lihm and Daniel Marchand and Antimo Marrazzo and Yuriy Mokrousov and Jamal I Mustafa and Yoshiro Nohara and Yusuke Nomura and Lorenzo Paulatto and Samuel Poncé and Thomas Ponweiser and Junfeng Qiao and Florian Thöle and Stepan S Tsirkin and Małgorzata Wierzbowska and Nicola Marzari and David Vanderbilt and Ivo Souza and Arash A Mostofi and Jonathan R Yates},
title = {Wannier90 as a community code: new features and applications},
journal = {J. Phys.: Condens. Matter}
}

@article{Rimmler2025,
  author = {B. H. Rimmler and B. Pal and S. S. P. Parkin},
  title = {Non-collinear antiferromagnetic spintronics},
  journal = {Nat. Rev. Mater.},
  volume = {10},
  pages = {109--127},
  year = {2025},
  doi = {10.1038/s41578-024-00706-w}
}

@article{Rout2019,
	title = {Field-induced topological {Hall} effect in the noncoplanar triangular antiferromagnetic geometry of Mn$_3$Sn},
	volume = {99},
	url = {https://link.aps.org/doi/10.1103/PhysRevB.99.094430},
	doi = {10.1103/PhysRevB.99.094430},
	number = {9},
	journal = {Phys. Rev. B},
	author = {Rout, Pradeep K. and Madduri, P. V. Prakash and Manna, Subhendu K. and Nayak, Ajaya K.},
	month = mar,
	year = {2019},
	pages = {094430},
}

@article{Song2021,
  author  = {C. Song and R. Zhang and L. Liao and Y. Zhou and X. Zhou
             and R. Chen and Y. You and X. Chen and F. Pan},
  title   = {Spin-orbit torques: Materials, mechanisms, performances,
             and potential applications},
  journal = {Prog. Mater. Sci.},
  volume  = {118},
  pages   = {100761},
  year    = {2021},
  doi     = {10.1016/j.pmatsci.2020.100761}
}

@article{Song2026,
  author    = {Song, Ziyin and Qi, Ziyue and Fang, Chen and
               Fang, Zhong and Weng, Hongming},
  title     = {Unified Symmetry Classification of Magnetic Orders
               via Spin Space Groups: {Prediction} of Coplanar
               Even-Wave Phases},
  journal   = {Phys. Rev. X},
  volume    = {16},
  number    = {3},
  pages     = {031038},
  year      = {2026},
  month     = aug,
  publisher = {American Physical Society},
  doi       = {10.1103/zy7s-j86r},
  url       = {https://doi.org/10.1103/zy7s-j86r}
}

@article{Taguchi2001,
author = {Y. Taguchi  and Y. Oohara  and H. Yoshizawa  and N. Nagaosa  and Y. Tokura },
title = {Spin Chirality, Berry Phase, and Anomalous Hall Effect in a Frustrated Ferromagnet},
journal = {Science},
volume = {291},
number = {5513},
pages = {2573-2576},
year = {2001},
doi = {10.1126/science.1058161},
URL = {https://www.science.org/doi/abs/10.1126/science.1058161},
}

@article{Tsai2020,
	title = {Electrical manipulation of a topological antiferromagnetic state},
	volume = {580},
	issn = {1476-4687},
	url = {https://doi.org/10.1038/s41586-020-2211-2},
	doi = {10.1038/s41586-020-2211-2},
	number = {7805},
	journal = {Nature},
	author = {Tsai, Hanshen and Higo, Tomoya and Kondou, Kouta and Nomoto, Takuya and Sakai, Akito and Kobayashi, Ayuko and Nakano, Takafumi and Yakushiji, Kay and Arita, Ryotaro and Miwa, Shinji and Otani, Yoshichika and Nakatsuji, Satoru},
	month = apr,
	year = {2020},
	pages = {608--613},
}

@article{Xiao2022,
  title = {Intrinsic Nonlinear Electric Spin Generation in Centrosymmetric Magnets},
  author = {Xiao, Cong and Liu, Huiying and Wu, Weikang and Wang, Hui and Niu, Qian and Yang, Shengyuan A.},
  journal = {Phys. Rev. Lett.},
  volume = {129},
  issue = {8},
  pages = {086602},
  numpages = {6},
  year = {2022},
  month = {Aug},
  publisher = {American Physical Society},
  doi = {10.1103/PhysRevLett.129.086602},
  url = {https://link.aps.org/doi/10.1103/PhysRevLett.129.086602}
}

@article{Xiao2023,
  title = {Time-Reversal-Even Nonlinear Current Induced Spin Polarization},
  author = {Xiao, Cong and Wu, Weikang and Wang, Hui and Huang, Yue-Xin and Feng, Xiaolong and Liu, Huiying and Guo, Guang-Yu and Niu, Qian and Yang, Shengyuan A.},
  journal = {Phys. Rev. Lett.},
  volume = {130},
  issue = {16},
  pages = {166302},
  numpages = {6},
  year = {2023},
  month = {Apr},
  publisher = {American Physical Society},
  doi = {10.1103/PhysRevLett.130.166302},
  url = {https://link.aps.org/doi/10.1103/PhysRevLett.130.166302}
}

@article{Xiao2024SSG,
  author  = {Xiao, Zhenyu and Zhao, Jianzhou and Li, Yanqi
             and Shindou, Ryuichi and Song, Zhi-Da},
  title   = {Spin Space Groups: Full Classification and Applications},
  journal = {Phys. Rev. X},
  volume  = {14},
  pages   = {031037},
  year    = {2024},
  doi     = {10.1103/PhysRevX.14.031037}
}

@article{Yin2022b,
	title = {Topological kagome magnets and superconductors},
	volume = {612},
	issn = {1476-4687},
	url = {https://doi.org/10.1038/s41586-022-05516-0},
	doi = {10.1038/s41586-022-05516-0},
	number = {7941},
	journal = {Nature},
	author = {Yin, Jia-Xin and Lian, Biao and Hasan, M. Zahid},
	month = dec,
	year = {2022},
	pages = {647--657},
}

@article{Yuan2020,
  title = {Giant momentum-dependent spin splitting in centrosymmetric low-$Z$ antiferromagnets},
  author = {Yuan, Lin-Ding and Wang, Zhi and Luo, Jun-Wei and Rashba, Emmanuel I. and Zunger, Alex},
  journal = {Phys. Rev. B},
  volume = {102},
  issue = {1},
  pages = {014422},
  numpages = {13},
  year = {2020},
  month = {Jul},
  publisher = {American Physical Society},
  doi = {10.1103/PhysRevB.102.014422},
  url = {https://link.aps.org/doi/10.1103/PhysRevB.102.014422}
}

@article{Zhang2026,
  author = {J. Zhang and R. Fang and Z. Zhou and X. Li},
  title = {Staggered nonlinear spin generations in centrosymmetric altermagnets under electric current},
  journal = {Chin. Phys. Lett.},
  volume = {43},
  pages = {020711},
  year = {2026},
  doi = {10.1088/0256-307X/43/2/020711}
}

@article{ZhaoK2020,
author = {Kan Zhao  and Hao Deng  and Hua Chen  and Kate A. Ross  and Vaclav Petříček  and Gerrit Günther  and Margarita Russina  and Vladimir Hutanu  and Philipp Gegenwart },
title = {Realization of the kagome spin ice state in a frustrated intermetallic compound},
journal = {Science},
volume = {367},
number = {6483},
pages = {1218-1223},
year = {2020},
doi = {10.1126/science.aaw1666}
}

@article{ZhaoK2024,
	title = {Discrete degeneracies distinguished by the anomalous {Hall} effect in a metallic kagome ice compound},
	volume = {20},
	issn = {1745-2481},
	url = {https://doi.org/10.1038/s41567-023-02307-w},
	doi = {10.1038/s41567-023-02307-w},
	number = {3},
	journal = {Nat. Phys.},
	author = {Zhao, K. and Tokiwa, Y. and Chen, H. and Gegenwart, P.},
	month = mar,
	year = {2024},
	pages = {442--449},
}

@article{Zhou2016,
  title = {Predicted Quantum Topological Hall Effect and Noncoplanar Antiferromagnetism in ${\mathrm{K}}_{0.5}{\mathrm{RhO}}_{2}$},
  author = {Zhou, Jian and Liang, Qi-Feng and Weng, Hongming and Chen, Y. B. and Yao, Shu-Hua and Chen, Yan-Feng and Dong, Jinming and Guo, Guang-Yu},
  journal = {Phys. Rev. Lett.},
  volume = {116},
  issue = {25},
  pages = {256601},
  numpages = {5},
  year = {2016},
  month = {Jun},
  publisher = {American Physical Society},
  doi = {10.1103/PhysRevLett.116.256601},
  url = {https://link.aps.org/doi/10.1103/PhysRevLett.116.256601}
}

@article{Zhou2019,
  title = {Spin-order dependent anomalous Hall effect and magneto-optical effect in the noncollinear antiferromagnets ${\mathrm{Mn}}_{3}X\mathrm{N}$ with $X=\mathrm{Ga}$, Zn, Ag, or Ni},
  author = {Zhou, Xiaodong and Hanke, Jan-Philipp and Feng, Wanxiang and Li, Fei and Guo, Guang-Yu and Yao, Yugui and Bl\"ugel, Stefan and Mokrousov, Yuriy},
  journal = {Phys. Rev. B},
  volume = {99},
  issue = {10},
  pages = {104428},
  numpages = {13},
  year = {2019},
  month = {Mar},
  publisher = {American Physical Society},
  doi = {10.1103/PhysRevB.99.104428},
  url = {https://link.aps.org/doi/10.1103/PhysRevB.99.104428}
}

@article{Zhou2023,
	title = {Spin-{Chirality}-{Driven} {Quantum} {Anomalous} and {Quantum} {Topological} {Hall} {Effects} in {Chiral} {Magnets}},
	volume = {23},
	issn = {1530-6984},
	url = {https://doi.org/10.1021/acs.nanolett.3c01332},
	doi = {10.1021/acs.nanolett.3c01332},
	number = {12},
	journal = {Nano Lett.},
	author = {Zhou, Xiaodong and Feng, Wanxiang and Li, Yinwei and Yao, Yugui},
	month = jun,
	year = {2023},
	pages = {5680--5687},
}

@article{Zhou2024,
  author  = {Zhou, Zhichao and Wang, Huiqian and Li, Xiao},
  title   = {Multiple Valley Modulations in Noncollinear Antiferromagnets},
  journal = {Nano Lett.},
  volume  = {24},
  number  = {37},
  pages   = {11497--11503},
  year    = {2024},
  doi     = {10.1021/acs.nanolett.4c02849}
}

@article{Zhu2024,
	title = {Observation of plaid-like spin splitting in a noncoplanar antiferromagnet},
	volume = {626},
	issn = {1476-4687},
	url = {https://doi.org/10.1038/s41586-024-07023-w},
	doi = {10.1038/s41586-024-07023-w},
	number = {7999},
	journal = {Nature},
	author = {Zhu, Yu-Peng and Chen, Xiaobing and Liu, Xiang-Rui and Liu, Yuntian and Liu, Pengfei and Zha, Heming and Qu, Gexing and Hong, Caiyun and Li, Jiayu and Jiang, Zhicheng and Ma, Xiao-Ming and Hao, Yu-Jie and Zhu, Ming-Yuan and Liu, Wenjing and Zeng, Meng and Jayaram, Sreehari and Lenger, Malik and Ding, Jianyang and Mo, Shu and Tanaka, Kiyohisa and Arita, Masashi and Liu, Zhengtai and Ye, Mao and Shen, Dawei and Wrachtrup, Jörg and Huang, Yaobo and He, Rui-Hua and Qiao, Shan and Liu, Qihang and Liu, Chang},
	month = feb,
	year = {2024},
	pages = {523--528},
}

@article{Zhu2025,
  author  = {Zhu, Haiyuan and Li, Jiayu and Chen, Xiaobing
             and Yu, Yutong and Liu, Qihang},
  title   = {Magnetic geometry induced quantum geometry
             and nonlinear transports},
  journal = {Nat. Commun.},
  volume  = {16},
  pages   = {4882},
  year    = {2025},
  doi     = {10.1038/s41467-025-60128-2}
}

@misc{SM_NSG,
  note = {See Supplementary Materials.}
}
\end{document}